\documentclass[a4paper,fleqn]{cas-sc}

\usepackage[authoryear,longnamesfirst]{natbib}
\usepackage{xcolor,ulem,todonotes}

\def\tsc#1{\csdef{#1}{\textsc{\lowercase{#1}}\xspace}}
\tsc{WGM}
\tsc{QE}
\tsc{EP}
\tsc{PMS}
\tsc{BEC}
\tsc{DE}

\newtheorem{theorem}{Theorem}

\newdefinition{remark}{Remark}
\newtheorem{definition}{Definition}
\newtheorem{proposition}{Proposition}

\newproof{proof}{Proof}
\newproof{pot}{Proof of Theorem \ref{thm2}}

\DeclareMathOperator{\diag}{diag}
\newcommand{\hb}{\mathbf{h}} 
\newcommand{\fb}{\mathbf{f}} 
\newcommand{\sbb}{\mathbf{s}} 
\newcommand{\lambdab}{\boldsymbol{\lambda}}     
 \newcommand{\phib}{\boldsymbol{\phi}}  
\newcommand{\Mb}{\mathbf{M}} 
\newcommand{\Ab}{\mathbf{A}}
\newcommand{\Eb}{\mathbf{E}}
\newcommand{\ones}{\mathbf{1}_N} 
\newcommand{\hr}{h^{[n]}}  
\newcommand{\Er}{E^{[n]}}

\begin{document}
\let\WriteBookmarks\relax
\def\floatpagepagefraction{1}
\def\textpagefraction{.001}
\shorttitle{Modeling and optimization of financial networks mediated by a CCP using NDDEs}
\shortauthors{A. Alla, M. Herty, J. Liu, G. Puppo}

\title [mode = title]{Modeling and optimization of financial networks mediated by a Central Counterparty using delay differential equations}   

\author[1]{Alessandro Alla}[]
\cormark[1] 
\ead{alessandro.alla@uniroma1.it}   

\author[2]{Michael Herty}[]
\ead{herty@igpm.rwth-aachen.de} 

\author[1,2]{Jiehong Liu}[]
\ead{liu@igpm.rwth-aachen.de} 

\author[1]{Gabriella Puppo}[]
\ead{gabriella.puppo@uniroma1.it}

\affiliation[1]{organization={Dipartimento di Matematica, Sapienza University of Rome},
                addressline={Piazzale Aldo Moro 5}, 
                postcode={00185}, 
                city={Rome},
                country={Italy}}
     
\affiliation[2]{organization={Institut für Geometrie und Praktische Mathematik, RWTH Aachen University},
                addressline={Templergraben 55}, 
                postcode={D-52062}, 
                city={Aachen},
                country={Germany}}

\cortext[cor1]{Corresponding author} 



\begin{abstract} 
We propose a continuous model based on neutral time delay differential equations (NDDEs) to improve a DebtRank discrete-time dynamical model proposed to simulate the propagation of shocks in financial markets regulated by a Central Counterparty (CCP). The model incorporating margin requirements provides a complete trajectory of the system revealing the state dynamics between discrete intervals and enables a more rigorous theoretical analysis including stability and the derivation of analytical solutions under specific conditions. The equivalence between the discrete and continuous formulations is demonstrated through numerical testing. Furthermore, we perform a multi-objective optimization problem based on the continuous NDDEs model to calibrate key systemic parameters. The results provide actionable intervention strategies for CCPs to manage clearing markets and enhance systemic resilience.
\end{abstract}

\begin{graphicalabstract}
\centering
\includegraphics{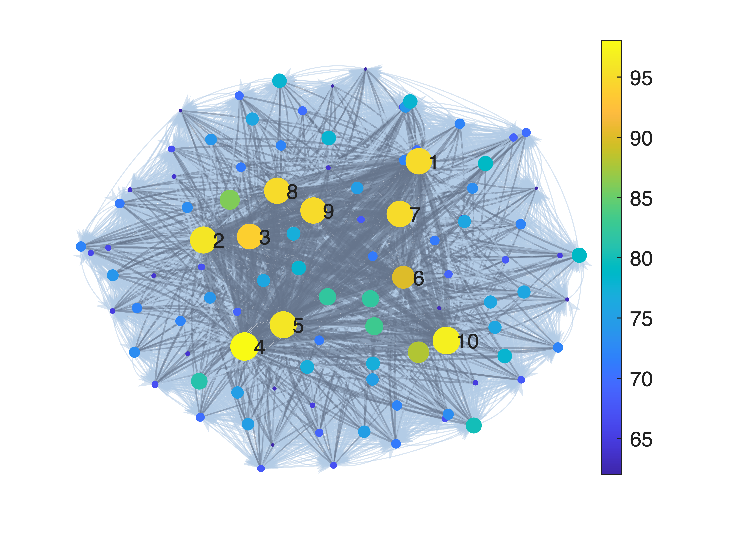}
\end{graphicalabstract}

\begin{highlights}
\item A central counterparty (CCP) is a financial institution acting as an intermediary between buyers and sellers of over-the-counter (OTC) derivatives to guarantee the terms of a trade in case of insolvency of one of the parties. We extend the basic model of \cite{Bardoscia2015} by introducing the CCP’s ability to cover losses as a time-varying variable, which is driven by the adequacy of margins and the magnitude of systemic shocks. This improvement enables a more precise assessment of financial institutions' potential losses under the joint effects of initial margin stress and network-based risk propagation in centrally cleared markets.
\item We propose a continuous counterpart of the discrete model and identify the necessary condition for the stability of the financial market.
\item By solving a multi-objective optimization problem, we can obtain actionable intervention strategies for CCPs for risk management.
\end{highlights}


\maketitle

\section{Introduction}  \label{sec:intro}

The DebtRank methodology has emerged as a fundamental tool to quantify the impact on financial networks of systemic risk under market shocks. The global financial system is increasingly understood not merely as a collection of isolated institutions, but as a complex, interconnected network. In this framework, financial institutions act as nodes, while their balance sheet interconnections—such as interbank loans and derivative contracts—form the edges. While this interconnectedness facilitates efficient capital allocation, it simultaneously functions as a channel for risk propagation \cite{ChanLau2009,Nier2008,Krause2012}. A localized shock to a single institution can cascade through these links, amplifying the initial distress and potentially destabilizing the entire system \cite{Caccioli2014,Bardoscia2017}. Therefore, accurately modeling these contagion mechanisms is important for financial stability. 

The original DebtRank model proposed in \cite{Battiston2012} moves beyond simple default-cascade threshold models by accounting for the distress propagated by institutions even before they default, measuring the feedback effects of mark-to-market valuation losses. The literature on DebtRank has since evolved to address specific transmission channels. Later in \cite{Bardoscia2015}, the authors refined the framework by providing a microscopic foundation that focuses specifically on credit shocks, demonstrating how the devaluation of interbank assets propagates distress linearly in the early stages of a crisis. Subsequently, in \cite{Cimini2016} the model has been expanded by integrating funding liquidity shock and demonstrated that it significantly amplifies systemic losses compared to models based on credit risk alone. Furthermore, the DebtRank framework has been adapted to quantify financial distress contagion between interconnected members to assess the adequacy of default funds, showing that standard stress tests often underestimate the potential losses faced by the Central Clearing Counterparty (CCP) \cite{Poce2016}.

A critical component in mitigating the systemic risk is the CCP. By interposing itself between the buyer and the seller of a contract—a process known as novation—a CCP fundamentally alters the network topology. Through novation, the CCP becomes the buyer to every seller and the seller to every buyer, effectively transforming a complex, cyclic network of bilateral exposures into a "hub-and-spoke" structure, thereby reducing interconnectedness and facilitating multilateral netting \cite{CCP2014}. To manage the concentrated risk it assumes, a CCP relies on a strict "waterfall" mechanism of financial safeguards. While the exact rules of default waterfalls vary across CCPs, their main components are broadly similar. CCPs collect margins and default fund contributions from their clearing members (CMs). When a clearing member defaults, losses are absorbed according to a predefined waterfall: first by the defaulter’s margins, then by the mutualized default fund contributions of all clearing members, followed by a portion of the CCP’s dedicated own resources (the so-called skin in the game).

In \cite{Cimini2016}, the loss-absorption capacity of the CCP during risk propagation is assumed to be constant. In practice, however, this capacity may weaken over time if initial margin requirements are insufficient. Furthermore, while the collateral market guarantees the interbank transactions, excessive margin calls can act as a source of liquidity stress for Clearing Members (CMs). To account for both the contagion of network-driven losses and the individual impact of margin requirements, we extend the basic model of \cite{Bardoscia2015} by introducing the CCP's ability to cover losses as a time-varying variable, which is driven by the adequacy of initial margin and the magnitude of systemic shocks. This improvement enables a more precise assessment of financial institutions' potential losses under the joint effects of initial margin stress and network-based risk propagation in centrally cleared markets.

Retarded functional differential equations (RFDEs) describe a wide class of evolutionary systems which share the property that, at any time, the rate of the solution is determined  not only by the current value, but also by a discrete or distributed set of values of the solution in the past. The theory of RFDEs is of both theoretical and practical interest \cite{Bellen2003, Bellen2009_RT, Hale1993Intro}, as they provide a powerful model of many phenomena in applied sciences such as physics, biology, economics, and control theory \cite{Fridman2014, Rihan2021, O.Arino2006, Rodriguez2021}. We observe that the discrete DebtRank model can be interpreted as a numerical discretization of a specific class of RFDEs known as Neutral Delay Differential Equations (NDDEs). In these systems, the current derivative of the state depends only on discrete historical states, including its own values in the past.

 According to the above described function of CCPs, the objectives pursued by a CCP in financial markets are often conflicting. For instance, a CCP may desire to minimize systemic losses under a shock while simultaneously maintaining the lowest possible margin requirements. To address this, we formulate a multi-objective optimization problem \cite{Miettinen1998, Ehrgott2006, Jahn_Krabs1987, Steuer1989, Pardalos2018} based on the corresponding NDDEs framework, which facilitates rigorous theoretical analysis. By optimizing the key parameters in the model, we can obtain actionable intervention strategies for CCPs for risk management. 
 
In summary, this paper advances the state of the art by bridging network contagion models with advanced functional differential equations and optimization techniques. First, we extend the microscopic DebtRank framework to incorporate a time-varying loss-absorption capacity for CCPs, establishing a more realistic representation of financial safeguards under stress. Second, we formalize this continuous-time dynamic via a system of NDDEs, providing a rigorous mathematical analysis that includes existence and uniqueness proofs, analytical piecewise solutions, and exact sensitivity formulations. Finally, we implement a multi-objective optimization framework constrained by the NDDE model, delivering actionable, quantitative policy insights that effectively balance systemic risk mitigation with liquidity constraints in clearing markets.

The rest of the paper is organized as follows. Section \ref{sec:DebtRank} is devoted to the description of the adapted discrete DebtRank model and test results of the role the CCP during the risk propagation. In Section \ref{sec:NDDE}, we introduce the continuous model  formulated by a system of NDDEs, test the necessary condition for the stability of the system, and illustrate the consistency between the continuous and discrete models. In Section \ref{sec:MOP} we present the multi-objective optimization problem considered and the Pareto solutions computed with different methods. The conclusion is provided in Section \ref{sec: Conclusion}.

\section{The discrete DebtRank model with initial margin} \label{sec:DebtRank}
Following the framework of the DebtRank model as studied in  \cite{Battiston2012, Bardoscia2015, Cimini2016}, we consider a market composed of $N$ clearing members (CMs), cleared by a single CCP. After the credit crisis of 2007 to 2009, regulators require all standardized trades between financial institutions to be cleared through CCPs.
Nonstandard transactions, some foreign exchange transactions, and transactions with non-financial end users can continue to be cleared bilaterally. Under the new regulations, transactions that are cleared bilaterally between financial institutions will require similar amounts of collateral to those cleared through CCPs \cite{Hull_Riskmanagement2023}. For a generic CM $i$ in the considered market, its financial position at each date can be summarized by the balance sheet identity:
\begin{equation} \label{eq:equity}
    E_{i} = A_i - L_i = (A_{i}^{int} + A_{i}^{ext}) - (L_{i}^{int} + L_{i}^{ext}), \qquad i=1,\ldots, N,
\end{equation}
where $A_i$ and $L_i$ represent the total assets and liabilities of CM $i$ respectively. Both assets and liabilities are decomposed into two components: inter-CMs and extra-CMs. The inter-CMs assets of CM $i$ represent the total amount of outstanding loans to other CMs within the market, defined as $A_{i}^{int} = \sum_{j=1}^{N}A_{ij}$, where $A_{ij}$ is the amount of the loan granted by CM $i$ to CM $j$. The external assets $A_{i}^{ext}$ correspond to both assets to other CMs collateralized by the CCP and other assets to the rest of the financial system. For every inter-CMs asset $A_{ij}$ held by CM $i$, there exists a corresponding inter-CMs liability $L_{ji}=A_{ij}$ for CM $j$, so the total inter-CMs liabilities of CM $i$ is $L_{i}^{int}= \sum_{j=1}^{N}L_{ij}$. Additionally, each CM $i$ holds external liabilities $L_{i}^{ext}$ owed to both the CCP and financial institutions outside the market. The balance sheet identity of \eqref{eq:equity} defines the equity $E_i$ of CM $i$ as the difference between total assets and liabilities. A CM $i$ is considered to be in default if its total liabilities exceed its total assets, i.e., $E_{i} \le 0$. 

Since there are inter-CMs bilateral contracts this clearing market can be modeled as a directed network where nodes represent CMs and links represent interbank transactions. Given the interconnection nature, when the CM $i$ experiences an initial shock, which causes a decrease in its equity, this distress can propagate through the network to its counterparties. We consider the credit shock as a main channel for such a reverberation. Credit losses are related to counterparty risk, and are faced by lenders when their borrowers default and fail to fulfill their obligations. Due to the balance sheet structure of financial institutions, credit shocks may propagate even in the absence of defaults. A reduction in the equity of a borrower weakens its repayment capacity, leading to a devaluation of its lenders' interbank assets. This asset devaluation reduces the lenders equity through their balance sheet. As the lender's equity deteriorates, its own repayment capacity also declines, causing losses to be transmitted to its creditors in the same manner. This mechanism repeats recursively across the network, transmitting equity losses from one institution to its creditors.

The total guarantee fund amount used in the waterfall mechanism mentioned in Section \ref{sec:intro} is calibrated through regularly performed stress tests. In particular, according to EMIR (the European Market Infrastructures Regulation) , these stress tests should determine whether the CCP has sufficient resources to cover losses resulting from the default of at least the two CMs to which it has the largest exposure under “extreme but plausible” market conditions, the so-called cover 2 requirement. However, \cite{Poce2016} shows that a default fund calibrated only to the cover 2 requirement may be insufficient to contain systemic events, as contagion through the network can amplify the losses triggered by the default of two CMs beyond the level anticipated by the cover 2 requirement. As mentioned above, the CCP can also charge collateral for the transactions that are not cleared through the CCP. We assume that, for every interbank transaction, the borrower is required to post an initial margin equal to a fixed proportion $\mu$ of the transaction value before the shock occurs. Thus the available amount to use is independent of the shock. We aim to study whether this initial margin can be used to mitigate the propagation of losses through the network, and whether calibrating its level can reduce defaults and systemic losses arising from contagion. 

In \cite{Poce2016}, the parameter $\lambda$, representing the fraction of the loss incurred by a lender upon the default of a borrower in a market cleared by the CCP, is assumed to remain constant throughout the shock propagation process. In this paper, we treat this parameter as dynamic rather than fixed. We think that, when the CCP uses the initial margin to mitigate the propagation of risk, the loss incurred by a lender should depend on the adequacy of its borrower's initial margin. If the borrower's initial margin is insufficient to absorb the losses caused by its distress, the lender faces a higher loss given default, implying that a larger fraction of the exposure must be borne by the lender. Furthermore, we assume that the initial value of this parameter depends on market conditions, reflecting the effectiveness of the CCP's intervention. When it is 0, the CCP can completely offset the losses transmitted by the borrower through the initial margin, effectively preventing further contagion. When it is 1, although the CCP collects initial margins, it is unable to mitigate the propagation of risk, so the clearing members must bear the full losses themselves. Therefore, the larger its value, the less effective the initial margin is in mitigating contagion. 

In the following we incorporate the CCP's initial margin requirements for interbank transactions into the DebtRank framework to model in details how the CCP can intervene during the propagation of shocks.

\subsection{DebtRank model with initial margin}
As discussed above, we consider the impact of the CCP's intervention in the propagation of shocks through the financial network by imposing margin requirements on interbank transactions. Based on this mechanism, we extend the model in \cite{Bardoscia2015} to describe the evolution of CMs' potential equity losses during the process of risk propagation. 

We assume that once a shock enters the market, it reduces the equity of member institutions, thereby propagating risk through the network via the credit shock channel described above. We further assume that the risk propagates sufficiently fast such that, interbank assets are marked to market, while liabilities in balance sheets will keep their face value. The idea behind this assumption is that the effect of a borrower CM being under distress is almost immediately incorporated into the value of the interbank assets held by its creditors, while its obligations to its creditors do not change. 

Before a shock enters the market, the equity $E_i$ of CM $i$ is defined through its balance sheet identity \eqref{eq:equity}. For each interbank transaction, the CCP requires the borrower to post an initial margin at the fraction of $\mu$, that is, each CM need to post totally $C_{i}=\mu \sum_{j=1}^{N}A_{ji}$ as its initial margin. It is assumed that all banks have sufficient resources to meet the initial margin requirements. 

Based on the above assumptions, we model the process of shock propagation consisting of several rounds $\{n\}_{\ge 0}$ in the following. Let $\Er_{i}$ be the equity of CM $i$ at round $n$. The quantities involved are the relative change of equity at each round $n$: 
\begin{equation}\label{eq:h}
    \hr_{i} = \frac{E_{i}^{[0]} - \Er_{i}} {E_{i}^{[0]}},
\end{equation} 
which represent the vulnerability of CM $i$. By definition, $\hr_{i}=0$ when CM $i$ suffers no losses, and $\hr_{i}=1$ when CM $i$ defaults. The value of $\hr_{i}$ is non-decreasing and bounded between $0$ and $1$. 

At $n=0$, there is no distress in the market. The initial equity of CM $i$ is $E_{i}^{[0]} = E_{i} - C_{i}> 0$ since the amount $C_i$ posted as initial margin is assumed to be no longer available to the CM during the shock propagation. According to the definition of vulnerability we always have $h_{i}^{[0]} = 0$ for all $i$. Interbank assets are $A_{ij}^{[0]} = A_{ij}$ for all $i \ne j$. The available initial margin of each CM is given by $C_{i}^{[0]} = C_{i}$. 

 At round $n=1$, an initial shock $\mathbf{s} = (s_1, s_2, \dots, s_N), s_{i}\in [0,1], \forall i$ hits the market, causing each CM to lose a fraction $s_i$ of its equity, such that $E_{i}^{[1]} = (1 - s_{i})E_{i}^{[0]}$. By the definition of vulnerability we have $h_{i}^{[1]} = s_i, \forall i$. We consider stresses that are positive, thus $ \mathbf{s}\neq\mathbf{0} $. If CM $i$ defaults at this step (i.e., $E_{i}^{[1]} \le 0$), we set $h_{i}^{[1]} = 1$. Due to the delay in shock propagation, the impact of a borrower’s equity decline on the lender’s assets will occur in the next round. Therefore, at this round $A_{ij}^{[1]} = A_{ij}^{[0]}$ and $C_{i}^{[1]} = C_{i}^{[0]}$ for all $i, j$.

For the rounds $n \ge 2$, CMs face potential losses whenever their counterparties are in distress and unable to fulfill their obligations. The relative changes in the equity of borrowers are reflected as proportional changes in the assets of lenders at the subsequent time step:

\begin{equation} \label{eq:asset}
    A_{ij}^{[n]} = 
    \begin{cases} 
        A_{ij}^{[n-1]} \frac{E_{j}^{[n-1]}}{E_{j}^{[n-2]}} & \text{if } j \in \mathcal{A}^{[n-2]} \\ 
        0 & \text{if } j \notin \mathcal{A}^{[n-2]}.
    \end{cases}
\end{equation}

The set of active CMs at the $n$-th round, denoted by $\mathcal{A}^{[n]}$, consists of those CMs that have not defaulted up to the  $n$-th round: $\mathcal{A}^{[n]} = \{j : E_{j}^{[n]} > 0\}$. This assumed linear propagation mechanism indicates that if CM $j$ defaults, it defaults on all its interbank liabilities, meaning that its creditor CM $i$  will not recover the money that was lent to $j$ and $A_{ij}$ will be zero.

Iterating Equation \eqref{eq:asset} and expressing the dynamics in terms of vulnerability \eqref{eq:h}, the loss caused by CM $j$ to CM $i$ without CCP intervention is given by:  

\begin{equation}
     \mathcal{L}_{ji}^{[n]} = A_{ij}^{[n-1]} - A_{ij}^{[n]} = A_{ij}^{[0]}(h_{j}^{[n-1]} - h_{j}^{[n-2]}).
\end{equation}
The total losses caused by CM $j$ to other CMs are:
\begin{equation}  \label{eq:loss}
    \mathcal{L}_{j}^{[n]}  = \sum_{i=1}^{N} \mathcal{L}_{ji}^{[n]} = \sum_{i=1}^{N} A_{ij}^{[0]}(h_{j}^{[n-1]} - h_{j}^{[n-2]}).
\end{equation}

As described above, with the CCP's intervention, CM $i$ does not need to bear the entire loss $\mathcal{L}_{ji}^{[n]} $ caused by the distress of its borrower CM $j$. However, due to market constraints, creditors must absorb at least a fraction $\lambda$ of the loss. Equivalently, the CCP is able to cover at most $(1-\lambda)\mathcal{L}_{ji}^{[n]}$ for CM $i$ using the initial margin posted by CM $j$. Let $\lambda_{j}^{[n]}$ denote the fraction of losses borne by the creditors of CM $j$ at round $n$. If the CCP has sufficient initial margin posted by CM $j$, then $\lambda_{j}^{[n]} = \lambda$. Otherwise, if the remaining initial margin is insufficient to cover the maximum allowable share of losses, the CCP uses all of CM $j$'s remaining initial margin, which is able to cover a fraction  $\frac{C_{j}^{[n-1]}}{ \mathcal{L}_{j}^{[n]}}$ of losses for all its creditors. Then the creditors need to bear the remaining losses. Finally, if $j$ has no remaining initial margin, its creditors must bear all the losses caused by its distress, and therefore, in this case $\lambda_{j}^{[n]} = 1$.  Therefore, we have 

\begin{equation} \label{eq:lambda}
    \lambda_{j}^{[n]} = 
    \begin{cases} 
        \max \left(\lambda, 1-\frac{C_{j}^{[n-1]}}{ \mathcal{L}_{j}^{[n]}}\right) & \text{if } \mathcal{L}_{j}^{[n]} \ne 0 \\
        0 & \text{if } \mathcal{L}_{j}^{[n]} = 0.
    \end{cases}
\end{equation}
where $C_{j}^{[n]}$ denotes the remaining margins of CM $j$ in the CCP after round $n$.

Consider the losses caused by all borrowers of a generic CM $i$, the time evolution of its equity is then given by:

\begin{equation}
    E_{i}^{[n]} = \max\left\{0, E_{i}^{[n-1]} - \sum_{j=1}^{N} \lambda_{j}^{[n]} A_{ij}^{[0]} (h_{j}^{[n-1]} - h_{j}^{[n-2]}) \right\}.
\end{equation}

The maximum function in the equity equation ensures that equity never becomes negative; effectively, if a CM fails, its deficit does not propagate further beyond its default.

In terms of vulnerability, the dynamics become 
\begin{equation} \label{eq:CCP}    
    \hr_{i} = \min\left\{1, h_{i}^{[n-1]} + \frac{\sum_{j=1}^{N} \lambda_{j}^{[n]}A_{ij} (h_{j}^{[n-1]} - h_{j}^{[n-2]})}{E_{i}^{[0]}} \right\}.
\end{equation}

Then CM $j$ still has
\begin{equation}  \label{eq:margin}
 C_{j}^{[n]}=C_{j}^{[n-1]}-(1- \lambda_{j}^{[n]} ) \mathcal{L}_{j}^{[n]} 
\end{equation}
initial margin in the CCP. 

 The above described dynamics stops at $n^{*}$ when no more CMs can propagate their distress.

\subsection{Test 1: Impact of Initial Margin}
First, we need to build a market of inter-CMs bilateral exposures. As mentioned above this market can be represented as a directed weighted network, whose nodes are the CMs and links with assets as weight are the direct transactions between the CMs which constitute the ground for the propagation of financial distress. 

Consider a clearing market consisting of $N$ CMs and the known total assets $A_i$ for all CMs, we construct the balance sheet identity and the corresponding network structure according to the simplified procedure introduced by \cite{Poce2016}. The steps are as follows:

\begin{enumerate}[Step 1.]
\itemsep=0pt
\item Equity $E_i$ is a fixed proportion $c_e \in (0,1)$ of the total assets $A_i$ for all CMs, that is, $E_i =c_e A_i $. \\Then the total liabilities are $L_i = A_i - E_i =(1-c_e)A_i$.
\item Both interbank assets and interbank liabilities are set as a fixed proportion $c_a, c_l \in (0,1)$ of total assets and total liabilities, respectively, that is, $A_i^{int} = c_a A_i $, $L_i^{int} = c_l L_i$. 
\item The amount of the loan granted by CM $i$ to $j$, which represents the weighted link from $i$ to $j$ of the interbank network is:
$$
A_{ij}= \frac {z^{-1}+A_{i}^{int}L_{j}^{int}}{C^{int}} w_{ij}, \qquad
w_{ij} = 
\begin{cases}
1  &\mbox{with probability} \ p_{ij} = ((zA_i^{int} L_j ^{int})^{-1}+1)^{-1} \\
0 &\mbox{otherwise}
\end{cases}
$$
where $w_{ij}$ determines whether a directed exposure from CM $i$ to $j$ exists, $C^{int} = \sum_i A_i^{int}$ is the total volume of the inter-CMs market, and $z$ is a parameter that controls for the density of the network. Since transactions are bilateral, $A_{ij}$ is an asset for CM $i$ and also a liability for CM $j$. Therefore, we have $C^{int} = \sum_j L_j^{int}$. By a calculation, we can see that the construction preserves each CM's aggregate interbank assets in expectation, that is $\mathbb{E}[\sum_i A_{ij}] = A_i^{int}$, while allowing the individual bilateral exposures $A_{ij}$ to vary with the size of both lender $i$ and borrower $j$.
\end{enumerate}  

\begin{figure}
	\centering
	\includegraphics[width=.5\textwidth]{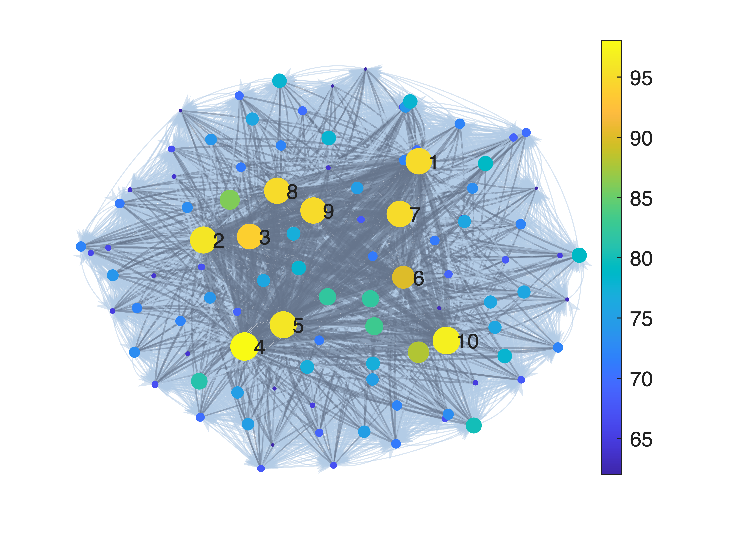}
	\caption{Test 1. Network with $N=100$ nodes. The size and color of each node are determined based on its out-degree. The top 10 nodes with the highest out-degrees are labeled with numbers. Edges extending from large banks are shown in darker lines. The width of the edges is proportional to their weights.}
	\label{fig: network}
\end{figure}

Consider a system with $N=100$ CMs. In our simulations, as in \cite{Poce2016}, we set $z=5\%$, corresponding to the density observed in the Italian interbank market e-MID at a daily aggregation level \cite{eMid}. To capture the "few giants, many small banks" characteristic observed in real-world financial markets, we divide the CMs into two groups according to their asset levels. Specifically, the first $10\%$ CMs are assigned relatively large total asset levels, with $A_i \sim \mathcal{U}(100,200), i=1,\ldots, 10$, while the remaining CMs are assigned smaller asset levels drawn from $\mathcal{U}(10,20)$, where $\mathcal{U}(100,200)$ and $\mathcal{U}(10,20)$ denote uniform distributions over $[100, 200]$ and $[10, 20]$, respectively. The large banks are indexed from $i=1$ to $10$, and the remaining CMs are indexed from $11$ to $100$. To ensure that CMs maintain sufficient capacity for margin payments, the parameters are set as $c_e=0.5, c_a=0.5$ and $c_l=0.8$. According to the construction of the network, both equity and interbank asset are proportional to total asset level, therefore, larger banks naturally have higher equity $E_i$ and interbank asset $A_i^{int}$. Since interbank asset $A_i^{int}$ enters the connection probability through step 3, we can see that larger banks have a higher probability of forming outgoing links and therefore tend to have higher out-degrees. The resulting network structure is illustrated in Figure \ref{fig: network}. All tests in the following are conducted based on this network configuration. 

\begin{figure}
	\centering
	 \begin{tabular}{ccc} 
         \includegraphics[width=.32\textwidth]{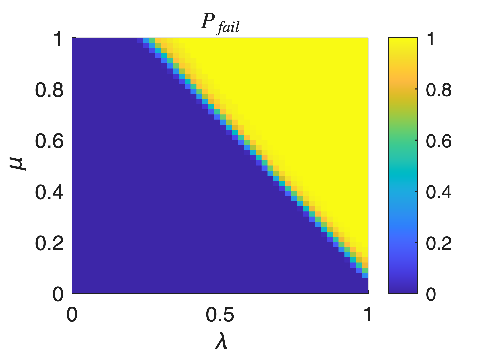}  &
         \includegraphics[width=.32\textwidth]{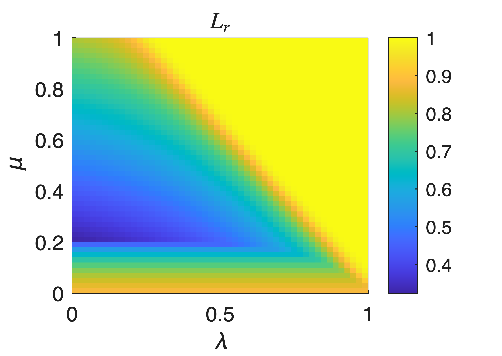} &
          \includegraphics[width=.32\textwidth]{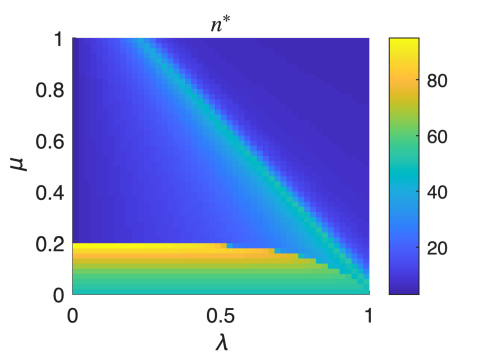}
         \end{tabular}
	\caption{Test 1. Impact of a distributed initial shock ($s=0.2$) on the percentage of failed CMs (left panel) and the relative total loss (middle panel) after shock propagation subsides. The number of propagation rounds $n^{*}$ required to reach steady state for different parameters $(\lambda, \mu)$ (right panel). }
	\label{fig: Test1_1}
\end{figure}

In this test, we want to see whether the CCP can use initial margin to protect the market under stress. Consider distributed initial shocks that cause a fraction $s$ of initial equity loss for each CM. We are interested in observing two quantities: the percentage of failed CMs $P_{fail} = \frac{\# \{ i : h_i^{[n^*]} = 1 \}}{N}$ and the relative total loss $\mathcal{L}_{r} = \frac{\sum E_i-E_i^{[n*]}}{\sum E_i}$ after the dynamics stops. Figure \ref{fig: Test1_1} shows these values for $s=0.2$. Under this scenario, the market would not experience defaults even without the CCP intervention. As shown in left plot, $P_{fail}=0$ when $\mu=0$. However, the middle plot indicates that the CCP can mitigate systemic losses, as there is a $\mu>0$ for any given $\lambda$ value that can reduce the relative total loss of the system. Since the outcomes correspond to the steady state of the dynamical system, the right plot shows how the number of propagation rounds $n^{*}$ required to reach equilibrium varies with $\lambda$ and $\mu$.

\begin{figure}
	\centering
	 \begin{tabular}{ccc} 
         \includegraphics[width=.32\textwidth]{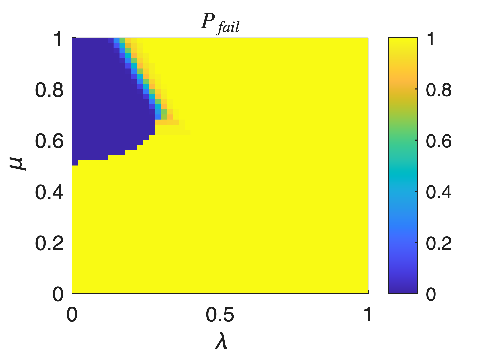}  &
         \includegraphics[width=.32\textwidth]{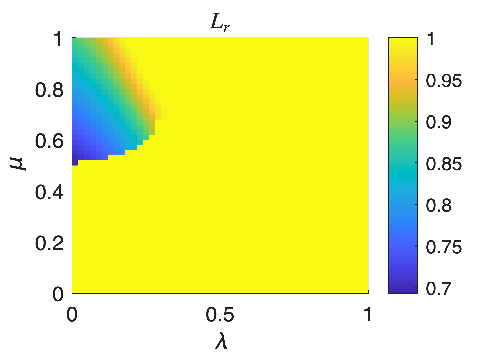} &
         \includegraphics[width=.32\textwidth]{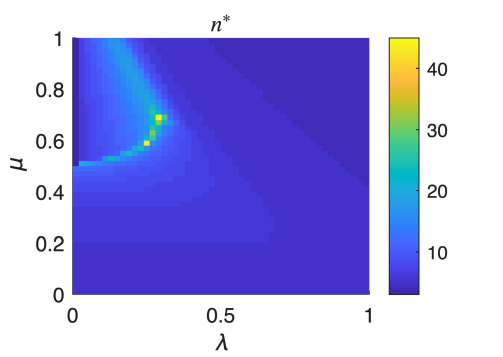}
         \end{tabular}
	\caption{Test 1. Percentage of failed CMs (left) and relative total loss (middle) after the propagation of a distributed initial shock of $s=0.5$ stops. The right panel shows how the number of propagation rounds $n^{*}$ required to reach equilibrium varies with $\lambda$ and $\mu$.}
	\label{fig: Test1_2}
\end{figure}

Figure \ref{fig: Test1_2} shows the results for $s = 0.5$. In this case, the role of the CCP becomes more critical. Without the security of initial margin ($\mu=0$), the entire market would collapse ($P_{fail}=1$). However, if $\lambda$ is excessively high, even collecting margin cannot prevent a market failure. 

\section{The continuous model} \label{sec:NDDE}
In this section, we introduce the continuous form corresponding to the above mentioned discrete model \eqref{eq:CCP} . By treating the shock propagation lag, that is, the time interval between successive rounds in the discrete dynamics, as the delay term,  \eqref{eq:CCP} can be interpreted as the Euler discretization scheme of the following continuous system of Neutral Delay Differential Equations (NDDEs) where the derivative of the state depends only on its own past value :

\begin{equation}\label{eq:NDDE}
\begin{cases} 
\hb'(t) = \fb(t, \hb'(t-\tau)), & t \in [t_{0}, T] \\ 
\hb(t) = \phib(t; \sbb) & t \in [t_{0}-\tau, t_{0}] 
\end{cases}
\end{equation}

where $\tau > 0$ denotes a constant time delay that may be regarded as the response period during which a CM's losses propagate to other financial institutions. $t_0$ is the initial time. $\phib(t; \sbb) $ is a given initial vector-valued function with a constant vector parameter $\sbb = (s_1, s_2, \dots, s_N) \in [0,1]^N $ representing the strength of the initial shock for each CM. 
To characterize our proposed financial contagion model within the general framework \eqref{eq:NDDE}, the function ${\bf f}$ is explicitly defined as follows:
\begin{equation}\label{eq:f}
\fb(t, \hb'(t-\tau)) = \Mb(\mu; \Ab, \Eb) \diag(\lambdab(t)) \hb'(t-\tau).
\end{equation}
The components of Equation \eqref{eq:f} are defined as follows:
\begin{itemize}
    \item $\Mb(\mu; \Ab, \Eb) \in \mathbb{R}^{N \times N}$ is a coefficient matrix determined by the scalar parameter $\mu$, a constant matrix $\Ab \in \mathbb{R}^{N \times N}$ composed of interbank assets $A_{ij}$, and a \sout{constant} vector $\Eb \in \mathbb{R}^{N}$ whose $i$-th component is pre-shock equity $E_i$. The specific form of the matrix elements is given by
 
  \begin{equation} \label{eq:M}
  \Mb_{ij} =\frac{\Ab_{ij}}{\Eb_{i}- \mu \sum_{j=1}^{N}\Ab_{ji}}.
 \end{equation}
 
The denominator represents the CMs' equity after the CCP has collected the margin, and we assume that it remains strictly positive for every $i$.
$\Mb$ is called the interbank leverage matrix. This form is a slight modification of the one used in \cite{Bardoscia2015} after incorporating the margin requirements.
  \item $\lambdab(t) = [\lambda_1(t), \dots, \lambda_N(t)]^\top: [t_{0}, T] \to \mathbb{R}^N$ is the time-varying proportion of losses borne by the CMs with elements $\lambda_i(t)$ for all $i = 1, \dots, N$ in form
  \begin{equation} \label{eq:lambda1}
  \lambda_{i}(t) =
  \begin{cases} 
   0, & \mbox{ if }\ h_{i}(t_0 + (k-1)\tau) - h_{i}(t_0 + (k-2)\tau)=0 \\
 max (\lambda,1-\frac{\mu- \sum_{l=2}^{k-1}(1-\lambda_{i}(t_0 + l\tau))(h_{i}(t_0 + (l-1)\tau) - h_{i}(t_0 + (l-2)\tau))}{h_{i}(t_0 + (k-1)\tau) - h_{i}(t_0 + (k-2)\tau)} ), & \mbox{otherwise}
\end{cases}
  \end{equation}
 for  $t \in [t_0 + (k-1)\tau, t_0 + k\tau)$ where $k = 1, 2 \dots$. 

This equation can be obtained by iterating \eqref{eq:lambda} using \eqref{eq:loss} and \eqref{eq:margin}. As mentioned above, creditors must absorb at least a fraction $\lambda$ of the loss caused by a borrower. As defined in \eqref{eq:lambda1} $\lambda_{i}(t)$ is a piecewise constant, with a constant value on each interval $[t_0 + (k-1)\tau, t_0 + k\tau)$. It relies not only on its own historical trajectories but also on the past distress level  $h_{i}(t)$ of the CM $i$. Essentially, the proportion of losses borne by the CM itself is dynamically calibrated based on the available margin and the magnitude of its own distress.

    \item $\diag(\lambdab(t))$ denotes the $N \times N$ diagonal matrix formed by the vector $\lambdab(t)$, such that:
    \begin{equation}
    (\diag(\lambdab(t)))_{ij} = 
    \begin{cases} 
    \lambda_i(t), & i = j \\ 
    0, & i \neq j 
    \end{cases}
    \end{equation}
    
    \item Finally, we restrict $\hb$ to be no greater than $1$ by setting $h_i = min(1,h_i), i=1, \dots, N$.
    
\end{itemize}
The choice of the NDDE system effectively captures the dynamics of financial markets, as shocks seldom propagate instantaneously and there is typically a propagation lag between a counterparty experiencing distress and the resulting asset devaluation affecting connected CMs.

Based on the discussion in Section 2.2 of \cite{Bellen2003} we have the following theorem.
\begin{theorem}[Existence and Uniqueness]
Consider the NDDE \eqref{eq:NDDE}, if $\fb$ is continuous with respect to $t$ and Lipschitz continuous with respect to $\hb'(t-\tau)$, and the initial functions $\phib$ and $\phib'$ are Lipschitz continuous, then a unique solution of \eqref{eq:NDDE} exists for $t \ge t_0$.
\end{theorem}

\begin{proof}
By employing the \textit{method of steps}, the equation can be integrated over successive subintervals  $[t_0 + (k-1)\tau, t_0 + k\tau]$ for $k=1,2,\dots$. 

On the first subinterval with $k=1$, the delayed term $\hb'(t-\tau)$ is determined by the given history $\phib'(t-\tau; s)$, which is known. Consequently, the NDDE reduces to a system of ordinary differential equations (ODEs) in terms of $\hb(t)$. Given the Lipschitz continuity of $\fb$ and $\phib$, the Picard-Lindelöf theorem guarantees a unique solution on this interval. Then for any subsequent subinterval, the delayed term $\hb'(t-\tau)$ is known from the unique solution obtained in the previous subinterval. This reduction to a sequence of initial value problems for ODEs ensures the existence and uniqueness of the solution over the entire interval.
\end{proof}

\begin{remark}
The function ${\bf f}$ defined in \eqref{eq:f} satisfies the hypotheses of Theorem 1 on every subinterval $[t_0 + (k-1)\tau, t_0 + k\tau)$ and hence for almost every $t$.
 Indeed, within each subinterval $[t_0 + (k-1)\tau, t_0 + k\tau)$, the time-varying parameter $\lambda(t)$ is constant, which ensures that ${\bf f}$ is continuous with respect to $t$. Furthermore, since ${\bf f}$ depends linearly on ${\bf h}'(t-\tau)$, the Lipschitz continuity condition with respect to the delayed derivative naturally holds on each step. Consequently, the existence and uniqueness of a unique solution are rigorously guaranteed over the entire time horizon.
\end{remark}

\subsection{Case of constant parameters: $\lambda_i(t) = \lambda$}
This specific scenario occurs if the margin is sufficient to cover the losses of the market due to the shock. Consider a system of NDDEs with a constant parameter $\lambda$:
\begin{equation}\label{eq:consNDDE} 
\begin{cases}
\hb'(t) = \lambda \Mb(\mu; \Ab, \Eb) \hb'(t-\tau), & t \in [t_{0}, T]  \\
\hb(t) = \phib(t; \sbb) , & t \in [t_{0}-\tau, t_{0}] 
\end{cases}
\end{equation}
According to the stability theory for neutral delay differential equations in \cite{Bellen2003}, to ensure asymptotic stability, the spectral radius, defined as the maximum of the absolute values of all eigenvalues, of $\lambda \Mb$ must be strictly less than unity, that is, $\rho(\lambda \Mb)  < 1$. The analysis of system stability in \cite{Bardoscia2015} also yielded similar results. 

\begin{proposition} \label{prop:analytic_sol}
Consider the NDDE \eqref{eq:consNDDE} with a linear initial history $\phib(t; \sbb)=  \sbb t$. For any $t \in [t_0 + (k-1)\tau, t_0 + k\tau]$ where $k = 1, 2 \dots$, the analytic solution $\hb(t)$ is given by the following piecewise closed-form expression:
\begin{equation} \label{eq:exact_sol}
\hb(t) = \left(\tau \sum_{i=0}^{k-1} (\lambda \Mb)^{i} \cdot \sbb \right)+ (\lambda \Mb)^{k}  \cdot \sbb \big( t - t_0 - (k-1)\tau \big),
\end{equation}
where $(\lambda \Mb)^i$ denotes the $i$-th power of the matrix $\lambda \Mb$.
\end{proposition}

\begin{proof}
For $t \in [t_0 + (k-1)\tau, t_0 + k\tau]$, the recurrence relation from \eqref{eq:consNDDE} yields:
\begin{equation} \label{eq:h_dev}
\hb'(t) = (\lambda \Mb)^k \phib'(t - k\tau; \sbb).
\end{equation}
Integrating \eqref{eq:h_dev} piecewise over the interval $[t_0+(k-1)\tau, t]$, we obtain:
\begin{equation}
\hb(t) = \hb \big(t_0+(k-1)\tau\big) + \int_{t_0+(k-1)\tau}^{t} (\lambda \Mb)^{k} \phib'(\xi - k\tau; \sbb) \, d\xi.
\end{equation}
Substituting the derivative of the linear history $ \phib'(t; \sbb) = \sbb$ and proceeding by induction on $k$, we have the closed-form solution \eqref{eq:exact_sol}.
\end{proof}

\begin{remark}
The solution $\hb(t)$ is continuous, but its derivative $\hb'(t)$ exhibits jump discontinuities at $t_{0}+(k-1)\tau$. 
\end{remark}

\begin{remark}
From \eqref{eq:h_dev} we can see that if $\rho(\lambda\Mb)  < 1$, the derivative term $\hb'(t)$ tends to zero as $k$ increases (i.e., as time progresses), in this case, the system is asymptotically stable.
\end{remark}

We now introduce the sensitivity equations with respect to the parameters $\lambda$ and $\mu$ to obtain gradient information, which are needed later in our multi-objective optimization problem described in Section \ref{sec:MOP}.
Consider the NDDE \eqref{eq:consNDDE} with a linear initial history $\phib(t; \sbb) = \sbb t$. Assuming that ${\bf M}(\mu)$ is continuously differentiable with respect to $\mu$ over the admissible parameter range, the solution $\hb(t; \lambda, \mu)$ is continuously differentiable with respect to the parameters $\lambda$ and $\mu$. The sensitivities $S_{\lambda}(t) = \frac{\partial \hb(t)}{\partial \lambda}$ and $S_{\mu}(t) = \frac{\partial \hb(t)}{\partial \mu}$ are given by the piecewise analytical forms derived in the following Proposition \ref{prop:sensitivity_lambda} and Proposition \ref{prop:sensitivity_mu}, respectively.

\begin{proposition} \label{prop:sensitivity_lambda}
Given the NDDE \eqref{eq:consNDDE} with a linear initial history $\phib(t;s) = \sbb t$, the sensitivity $S_{\lambda}(t)$ for $t \in [t_0 + (k-1)\tau, t_0 + k\tau]$ ($k=1,2,\dots$) is a continuous piecewise linear function given by:
\begin{equation} \label{eq:S_lambda_sol}
S_{\lambda}(t) = \left(\tau \sum_{i=1}^{k-1} \left( i \lambda^{i-1} \Mb^i \right)  \cdot \sbb\right) + k \lambda^{k-1} \Mb^k  \cdot \sbb \big[ t - (t_0 + (k-1)\tau) \big], \qquad  \mbox{for  } t \in [t_0 + (k-1)\tau, t_0 + k\tau]
\end{equation}
where $S_{\lambda}(t) = 0$ for $t \in [t_0 - \tau, t_0]$.
\end{proposition}

\begin{proof}
Differentiating \eqref{eq:consNDDE} with respect to $\lambda$ and using the commutativity of mixed partial derivatives we have $S'_{\lambda}(t)=\frac{\partial}{\partial t}\frac{\partial \hb}{\partial \lambda}=\frac{\partial}{\partial \lambda}\frac{\partial \hb}{\partial t} = \Mb \hb'(t-\tau) + \lambda \Mb \frac{\partial}{\partial \lambda} \hb'(t-\tau)$.  Then, we obtain the sensitivity equation:
\begin{equation} \label{eq:S_lam_proof}
S'_{\lambda}(t) = \lambda \Mb S'_{\lambda}(t-\tau) + \Mb \hb'(t-\tau).
\end{equation}

Since the initial state is independent of $\lambda$, $S_{\lambda}(t) = 0$ for $t \le t_0$. Substituting the expression for $\hb'(t)$ from \eqref{eq:h_dev} into \eqref{eq:S_lam_proof}, the derivative $S'_{\lambda}(t)$ can be determined recursively. For the $k$-th interval $[t_0 + (k-1)\tau, t_0 + k\tau]$, the derivative follows the general form:
\begin{equation}
S'_{\lambda}(t) = k \lambda^{k-1} \Mb^k \phib'(t - k\tau; \sbb).
\end{equation}
Integrating $S'_{\lambda}(t)$ piecewise over successive intervals we have the general solution 
\begin{equation}
S_{\lambda}(t) = S_{\lambda}(t_0+(k-1)\tau) + \int_{t_0+(k-1)\tau}^{t} k \lambda^{k-1} \Mb^k \phib'(\xi - k\tau; \sbb) \, d\xi
\end{equation}
Substituting the constant derivative of the initial history $\phib'(t; \sbb) = \sbb$, we get the closed-form expression \eqref{eq:S_lambda_sol}. 
\end{proof}

\begin{remark}
Note that while $S_{\lambda}(t)$ is continuous, it is not differentiable at the transition points $t = t_0 + (k-1)\tau$.
\end{remark}

\begin{proposition} \label{prop:sensitivity_mu}
Consider the NDDE \eqref{eq:consNDDE} with a linear initial history $\phib(t;s) = \sbb t$. The sensitivity of the solution with respect to the parameter $\mu$, defined as $S_{\mu}(t) = \frac{\partial \hb(t)}{\partial \mu}$, is a continuous piecewise linear function. For $t \in [t_0 + (k-1)\tau, t_0 + k\tau]$ ($k=1,2,\dots$), the analytical form of $S_{\mu}(t)$ is given by:
\begin{equation} \label{eq:S_mu_sol}
S_{\mu}(t) =  \tau \sum_{i=1}^{k-1} \left( i \lambda^{i} \Mb^{i-1} \Mb'_{\mu} \right)  \cdot \sbb+ k \lambda^{k} \Mb^{k-1} \Mb'_{\mu}  \cdot \sbb \big[ t - (t_0 + (k-1)\tau) \big], \qquad \mbox{for  } t \in [t_0 + (k-1)\tau, t_0 + k\tau]
\end{equation}
where $\Mb'_{\mu}$ is the matrix of partial derivative elements $\frac{\partial \Mb_{ij}}{\partial \mu}= \frac{\Ab_{ij} \sum_{r=1}^{N} \Ab_{ri}}{\left( \Eb_i - \mu \sum_{r=1}^{N} \Ab_{ri} \right)^2}$.
\end{proposition}

\begin{proof}
Differentiating \eqref{eq:consNDDE} with respect to $\mu$  we have
\begin{equation}
\frac{\partial}{\partial \mu} \left[ \hb'(t) \right] = \lambda \left[ \frac{\partial \Mb}{\partial \mu} \hb'(t-\tau) + \Mb(\mu) \frac{\partial}{\partial \mu} \left( \hb'(t-\tau) \right) \right]
\end{equation}
Applying the commutation of partial and time derivatives $\frac{\partial}{\partial \mu} \frac{d}{dt} = \frac{d}{dt} \frac{\partial}{\partial \mu}$, we obtain the equation for the sensitivity:
\begin{equation}
S_{\mu}'(t) = \lambda \Mb (\mu) S_{\mu}'(t-\tau) + \lambda \Mb'_{\mu} \hb'(t-\tau).
\end{equation}
By substituting the closed-form expression for $\hb'(t)$ from \eqref{eq:h_dev} and solving the recurrence relation, the derivative on the $k$-th interval is identified as:
\begin{equation}
S'_{\mu}(t) = k \lambda^{k} \Mb^{k-1} \Mb'_{\mu} \phib '(t - k\tau; \sbb).
\end{equation}
The general solution is obtained by piecewise integration:
\begin{equation}
S_{\mu}(t) = S_{\mu}(t_0+(k-1)\tau) + \int_{t_0+(k-1)\tau}^{t} k\lambda^{k} \Mb^{k-1}\Mb'_{\mu} \phib'(\xi - k\tau; \sbb) \, d\xi
\end{equation}
Given the linear initial condition $\phib'(t;s) = \sbb$, we have the closed-form expression \eqref{eq:S_mu_sol} .
\end{proof}

\subsection {Test 2: Spectral stability and CM defaults} 
This test simulates the conditions under which the system can maintain stability. 
We set $\tau =1$, $t_0 = \tau$, $T=30$ and a linear history function $\phib(t;s) = s \ones t$ for $t \in [t_0-\tau, t_0]$ where $ \ones$ denote the $N$-dimensional vector of all ones. To approximate \eqref{eq:NDDE} numerically, we define the step-size $dt=\frac{\tau}{m}$, where $m$ is a positive integer representing the number of subintervals within the delay period $\tau$. Let $\hb_{k}\approx \hb(t_{k})$ approximate the solution at time $t_k$ and let $\lambdab_{k}$ denote $ \lambdab(t_{k})$. The Euler scheme is given by
\begin{equation}\label{eq:euler}
\hb_{k}=\hb_{k-1}+\Mb(\mu; \Ab, \Eb) \diag(\lambdab_k)(\hb_{k-m+1}-\hb_{k-m}),\quad k \ge m+2.
\end{equation}

\begin{figure}
	\centering
	 \begin{tabular}{cc} 
         \includegraphics[width=.5\textwidth]{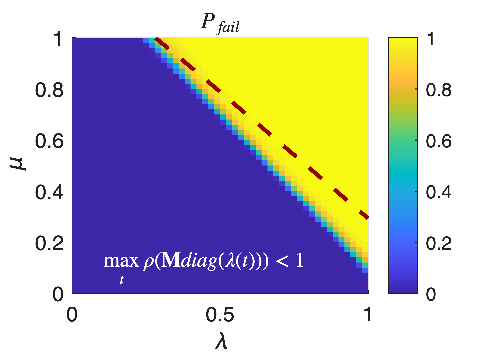}  &
         \includegraphics[width=.5\textwidth]{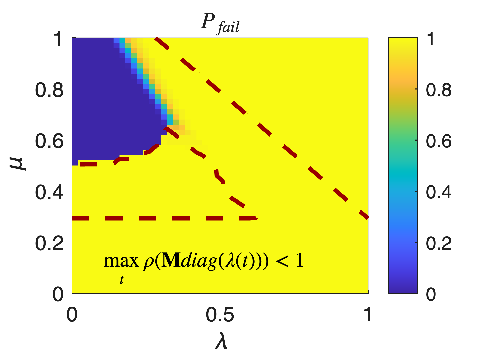}
         \end{tabular}
	\caption{Test 2. The proportion of failed CMs at time $T=30$ for $s=0.2$ (left) and $s=0.5$ (right). The color bar represents the value of $P_{fail}$ across the parameter space, where $\lambda$ is the desired fraction of the losses absorbed by CMs and $\mu$ is the fraction of margin requirement. The dark red dashed curve denotes the contour line for $\max\limits_{t} \rho(\mathbf{M}diag(\lambdab(t)))=1$. In the left plot, the region to the lower-left of the contour line is characterized by the maximum time-varying spectral radius remaining below 1. In the right plot, the corresponding region is enclosed between the two contour curves.}
	\label{fig: fail}
\end{figure}

\begin{figure}
	\centering
	   \includegraphics[width=0.5\textwidth]{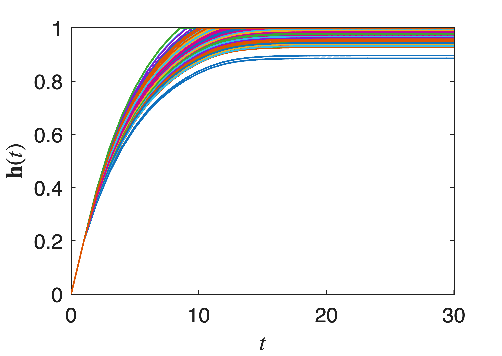}
	\caption{Test 2. Numerical solution of \eqref{eq:NDDE} with $dt=0.01$ for $s=0.2$, $\lambda=0.6$ and $\mu=0.55$.}
	\label{fig: s_0p2}
\end{figure}

\begin{figure}
	\centering
	 \begin{tabular}{cc} 
         \includegraphics[width=.45\textwidth]{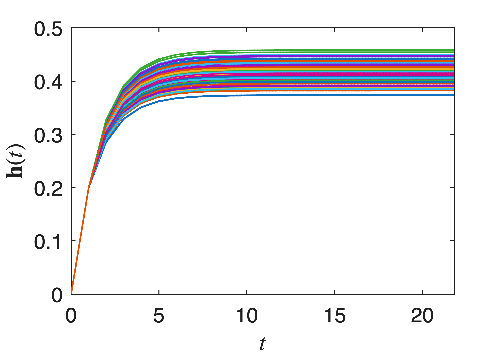}  &
         \includegraphics[width=.45\textwidth]{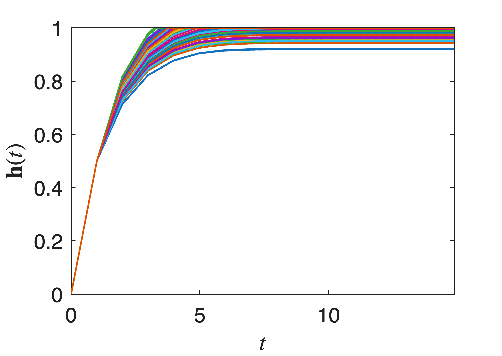} \\
         \end{tabular}
	\caption{Test 2. Numerical solutions of \eqref{eq:NDDE}  for $s=0.2$ (left) and $s=0.5$ (right), with $dt=0.01$, $\lambda=0.3$ and $\mu=0.7$. The  time-varing spectral radius remains below 1 over the simulated horizon for both shock scenarios.}
	\label{fig: h_differ_s}
\end{figure}

As mentioned above a CM $i$ is considered to be in default if $E_{i} \le 0$, that is, $h_i = 1$. Let $dt=0.01$ and $P_{fail} = \frac{\# \{ i : h_i(T) = 1 \}}{N}$ 
be the proportion of failed CMs at time T. Figure \ref{fig: fail} illustrates the proportion of CMs failures at time $T=30$ under various parameters $(\lambda, \mu)$. Drawing on the analysis of the constant case, the system's stability is ensured when the spectral radius of the parameter matrix $\lambda \Mb$ is less than 1. The contour for the maximum spectral radius of the time-varying matrix $\rho(\mathbf{M}diag(\lambdab(t)))$ over time is plotted in Figure \ref{fig: fail}. It can be observed that while the stability criterion ensures system convergence, it does not guarantee the market to obtain an equilibrium in which no CM fails. For instance, as shown in Figure \ref{fig: s_0p2}, for the initial shock $s=0.2$ with $\lambda=0.6$ and $\mu = 0.55$, the time-varying spectral radius remains below 1; however, some CMs eventually stabilize at a value  greater than 1, indicating that a portion of CMs still fail. Furthermore, Figure \ref{fig: fail} demonstrates that market stability depends not only on the spectral radius but also on the initial shock intensity $s$. As illustrated in Figure \ref{fig: h_differ_s}, for $\lambda=0.3$ and $\mu=0.7$, a larger $s$ may prevent the system from stabilizing within the all survive case, even if the time-varing spectral radius remains below 1 over the simulated horizon for both shock scenarios. While our study focuses on the continuous evolution of losses, the impacts of shock intensity and the interbank leverage matrix on market stability have also been discussed from the perspective of discrete models in \cite{Marchesani2024}.

\subsection{Test 3: Relation between discrete and continuous model}
This test compares the discrete dynamics \eqref{eq:CCP} with its continuous-time NDDE counterpart \eqref{eq:NDDE}. We identify one propagation round in the discrete model with one delay interval in the continuous model. In particular, if the uniform time interval between two consecutive rounds in the discrete dynamics is denoted by $\Delta t$, we set $\tau=\Delta t =1$. Hence, the discrete state $\hb^{[n]}$ is compared with the continuous state $\hb(t)$ at the time $t=n\tau$.

We consider a uniform initial shock $s=0.2$, that is, $s_{i}=0.2$ for all $i$. The initial condition for the NDDE \eqref{eq:NDDE} is still linear, that is, $\hb(t)=0.2\ones t$, for $0\le t \le \tau=1$. Recall that if $\lambdab(t)$ is constant, which also indicates that the initial margins collected by the CCP are sufficient to cover the required proportion of losses during the process of risk propagation, we can get the exact solution to \eqref{eq:NDDE} according to \eqref{eq:exact_sol}. Otherwise, we apply the scheme \eqref{eq:euler} to obtain the numerical solution. To quantify the difference between the discrete and continuous models, the relative error is defined as $R = \frac{\Vert \hb_{cont}^{\tau}-\hb_{disc} \Vert}{\Vert \hb_{disc}\Vert}$, where $\hb_{disc} = \{\hb^{[0]}, \hb^{[1]}, \dots,\hb^{[n^*]} \}$ is the propagation trajectory of the discrete model and $\hb_{cont}^{\tau} = \{\hb(0), \hb(\tau), \dots,\hb(n^*\tau)\}$ is the solution of the continuous model at $t=k\tau, k= 0,1,\dots, n^*$.

\begin{figure}
	\centering
	   \includegraphics[width=0.5\textwidth]{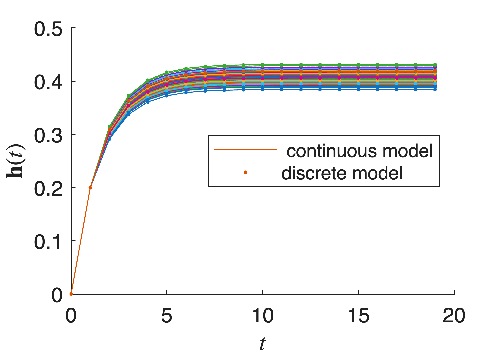}
	\caption{Test 3. $s=0.2, \lambda=0.5, \mu=0.3$. Comparison between the continuous and discrete models. Solid curves: exact solution of continuous model \eqref{eq:consNDDE} with delay term $\tau=1$. Markers: discrete model \eqref{eq:CCP}. The uniform time interval between two consecutive rounds in the discrete model is $\Delta t=1$.}
	\label{fig: test3_1}
\end{figure}

Set $\lambda=0.5$ and $\mu=0.3$.  In this scenario, the initial margin is sufficient throughout the propagation process, and therefore for all $i$, $\lambda_i^{[n]}=\lambda$ in the discrete model and $\lambda_i(t)=\lambda$ in the continuous model. The continuous NDDE consequently reduces to the constant-parameter system \eqref{eq:consNDDE}, for which the closed-form solution \eqref{eq:exact_sol} is available. Figure \ref{fig: test3_1} compares the exact solution to the continuous model with the propagation trajectory of the discrete model. As expected, the two models coincide at the sampling times $t=k\tau$, in fact  $R=3.01e-16$.

\begin{figure}
	\centering
	 \begin{tabular}{cc} 
         \includegraphics[width=.5\textwidth]{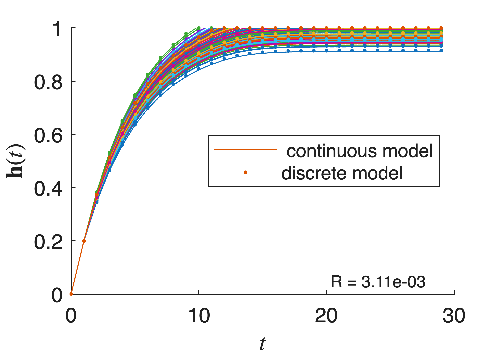}  &
         \includegraphics[width=.5\textwidth]{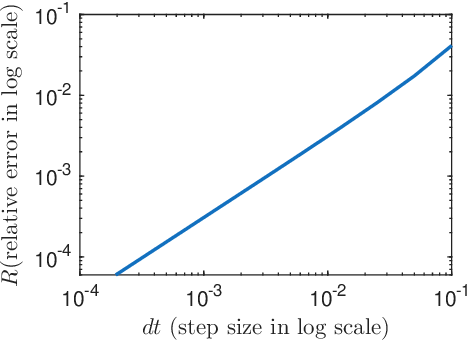}
         \end{tabular}
	\caption{Test 3. $s=0.2, \lambda=0.8, \mu=0.3$. Left: discrete model with $\Delta t=1$ (markers) and numerical solution of continuous model \eqref{eq:consNDDE} with delay term $\tau=1$ computed by Euler scheme \eqref{eq:euler} with step size $dt=0.01$ (solid curves). Right: the relative error $R$ (log scale) between the numerical solution of the continuous model and the propagation trajectory of the discrete model as a function of the step size $dt$ (log scale) for the numerical scheme.}
	\label{fig: test3_2}
\end{figure}

Instead, for $\lambda=0.8$ and $\mu= 0.3$, the available initial margin becomes insufficient during the propagation process. Therefore, $\lambdab^{[n]}$ in the discrete model, and the corresponding piecewise constant function $\lambdab(t)$ in the continuous model, vary over time according to \eqref{eq:lambda} and \eqref{eq:lambda1}, respectively. Since the closed-form formula \eqref{eq:exact_sol} applies only to constant-parameter system \eqref{eq:consNDDE}, it is not available in this case.
We compute the continuous solution using the Euler scheme \eqref{eq:euler} with step-size $dt=0.01$ and compare its values at $t=k\tau$ with the propagation trajectory of the discrete model. The left panel of Figure \ref{fig: test3_2} shows this comparison. The approximately linear trend with slope one in the right panel on the log-log scale indicates first-order convergence of the numerical solution of the continuous model to the discrete model as the time step decreases.

\section{The multi-objective problem} \label{sec:MOP}
In financial markets, in the context of CCP risk management, the objectives are often inherently contradictory; for instance, the desire to minimize margin requirements while simultaneously ensuring that the cleared market suffers minimal losses under shocks. Consequently, by performing multi-objective optimization based on the continuous NDDE model we can calibrate key systemic parameters to find some trade-off solutions. The results provide actionable intervention strategies for CCPs to manage clearing markets and enhance systemic resilience.

We consider that a CCP aims to balance two conflicting financial goals: 
\begin{itemize}
    \item Minimizing the relative total loss:
  \begin{equation}\label{loss}
         J_1(\mu, \lambda) = \frac{\sum_{i=1}^{N} E_i - E_i(T) }{\sum_{i=1}^{N} E_i} =  \frac{\sum_{i=1}^{N} E_i - (1-h_i^{\mu, \lambda}(T))E_i^0}{\sum_{i=1}^{N} E_i}.
  \end{equation}
     where $h_i^{\mu, \lambda}(T)$ denotes the state of CM $i$ at time $T$ given parameters $\mu$ and $\lambda$ and $E_i^0$ represents the residual initial equity of the CM $i$ after the collection of margins.
     \item  Minimizing the margin requirements imposed on banks
          $$ J_2(\mu, \lambda) = \mu $$
\end{itemize}

The optimization problem is subject to the system dynamics described by the NDDE \eqref{eq:NDDE}. Then, we consider the following multi-objective optimization problem which is formulated to find the decision variables $(\mu, \lambda)$ that minimize two objective functions simultaneously:
\begin{equation} \label{eq:MOP} 
\begin{aligned}
  & \min_{\lambda, \mu} \quad & \mathbf{J}(\lambda, \mu) = [J_1(\lambda, \mu), J_2(\lambda, \mu)] \\
  & \text{subject to} \quad \eqref{eq:NDDE}
\end{aligned}
\end{equation}

The feasible decision space is defined as the set $\mathbf{X}=\{(\lambda, \mu) \mbox{ s.t. } 0 \le \lambda \le 1, 0 \le \mu \le 1\}$. The feasible criterion space is defined as the set $\mathbf{Y}=\{\mathbf{J}(\lambda, \mu)| (\lambda, \mu)\in \mathbf{X})\}$.
Multi-objective optimization is characterized by the non-uniqueness of their solutions. Since it is impossible to optimize all objectives simultaneously, the goal is to find a set of trade-off optimal solutions --- the Pareto optimal set --- rather than a single global optimum. This principle defines an optimum as a point where no single objective can be further improved without degrading at least one of the other objectives. 

In terms of the above multi-objective problem \eqref{eq:MOP} Pareto optimality (Pareto 1906 ) \cite{Carmichae1980_pareto} is defined as follows:

\begin{definition}[Pareto Optimality]
A point $(\lambda^*, \mu^*)$ is Pareto optimal if there is no other solution $(\lambda, \mu)$ such that $J_i(\lambda, \mu) \le J_i(\lambda^*, \mu^*)$ for $i=1,2$ and there exists $i \in \{1,2\}$ s.t $J_i(\lambda, \mu) < J_i(\lambda^*, \mu^*)$.
\end{definition}
The set of all Pareto optimal solutions is called the Pareto set, denoted by $\mathbf{X}^*$. The set $\mathbf{Y}^*= \{\mathbf{J}(\lambda^*, \mu^*)|(\lambda^*, \mu^*) \in \mathbf{X}^*\}$ is called the Pareto front. Intuitively, the Pareto Front represents the optimal trade-off boundary between the two conflicting objectives. For any point on this front, it is impossible to further reduce the systemic relative loss without increasing the margin cost, and vice versa. 

\subsection{Scalarization strategy} \label{sec: scalar}

A classic way to solve \eqref{eq:MOP} is to use a scalarization strategy \cite{Miettinen1998} which reduces the multi-objective problem to a number of single-objective sub-problems. Among the possible scalarization strategies, we consider the approximation sub-problems with weighted Chebyshev method where the single-objective sub-problems are given by 
\begin{equation} \label{eq: weighted problem}
\min_{\lambda, \mu} \max_{i=1,2} \omega_i \vert J_i(\lambda, \mu) - z_i^*\vert
\end{equation}
where  $z_i^*$ represents the global minimum of objective $J_i$ and weight $\omega=\{ \omega_1, \omega_2\}$ is a vector belonging to the unit simplex such that $\Omega := \{\omega \in \mathbb{R}^2_{\ge 0} \vert \omega_1+\omega_2 =1 \}$.

The relation between the scalarized problems and the original multi-objective problem is given by the following results (Corollary 3.4.4 in \cite{Miettinen1998}) .

\begin{theorem} 
If the weighted Chebyshev problem \eqref{eq: weighted problem} has a unique solution, it is Pareto optimal for problem \eqref{eq:MOP}.
\end{theorem}

A key benefit of this approach is its ability to handle non-convex multi-objective optimization problems.

\subsection{Test 4: Pareto Optimization}

\begin{figure}
	\centering
	\begin{tabular}{cc} 
         \includegraphics[width=.5\textwidth]{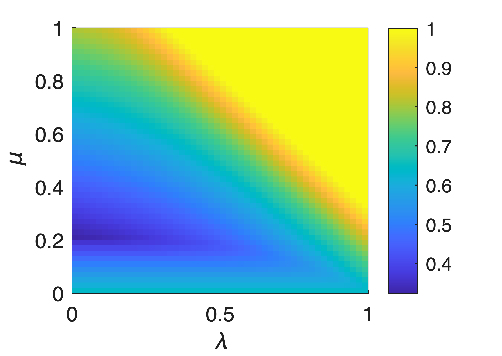}  &
	   \includegraphics[width=0.5\textwidth]{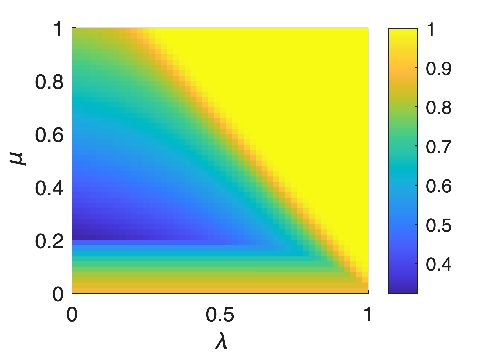}
	   \end{tabular}
	\caption{Test 4. $J_1(\mu,\lambda)$ : the distribution of relative total loss \eqref{loss} as it varies with the parameters $\lambda$ (CM loss-bearing ratio) and $\mu$ (margin ratio) at $T=5$ (left) and $T=30$ (right) for $s=0.2$. Since the relative loss is non-decreasing over time for a fixed parameter pair, the longer time horizon captures additional rounds of loss propagation and consequently exhibits a larger high-loss region.}
	\label{fig: test4_1}
\end{figure}

Setting $s=0.2$, Figure \ref{fig: test4_1} illustrates the distribution of the first objective function, the relative total loss $J_1(\mu,\lambda)$ defined in \eqref{loss}, over the parameter space at two different evaluation times, $T=5$ and $T=30$. For a fixed pair of parameters $(\lambda,\mu)$, the relative total loss is non-decreasing with respect to time, since the vulnerability $h_i(t)$ represents cumulative equity losses and does not decrease during the propagation process. As a consequence, the loss observed at $T=30$ is generally no smaller than that at $T=5$, and the high-loss region becomes larger in the right panel. If the propagation process has already reached its steady state before $T=5$, however, the loss remains unchanged between the two horizons. Since the following optimization is performed with $T=30$, we focus primarily on the loss distribution shown in the right panel.

We can divide the parameter regions into a high-loss zone (yellow area) and a low-loss zone (dark area) based on the relative total loss values. For the high-loss zone, the system suffers the most severe relative loss when the CMs loss-bearing ratio is too high and the margin requirements are also at a high level. That is, in addition to paying high margins, banks are also required to bear a high proportion of losses themselves. Furthermore, as $\mu$ increases, the loss-bearing ratio of CMs that are within their capacity decreases. 

In the low-loss zone, we observe a minimum loss point around ($\lambda=0, \mu=0.2$), where the collected margin is appropriate and sufficient to cover all losses. At this point, the system does not need to bear any additional losses after paying the margin, and this parameter setting effectively controls the propagation of losses. However, if $\mu$ falls below this value, the CCP's risk-absorption capacity is constrained by the adequacy of initial margin. According to the equation \eqref{eq:lambda1}, when margin is insufficient to absorb the target loss fraction $(1-\lambda)$, the effective time-varying loss-bearing parameter $\lambda_{i}(t)$ is driven by the available margin rather than the initial setting $\lambda$. As a result, in this low margin regime, varying the initial setting of $\lambda$ yields no effect, and the resulting systemic loss remains uniformly high,  coinciding with the scenario where $\lambda$ is close to 1.

According to the $\max$ function in \eqref{eq:lambda}, the actual self-coverage rate of the bank is determined by $\mu$ and it will be greater than $\lambda$. This explains why, for the same $\mu$, the loss remains constant across different $\lambda$ values. If $\mu$ is too small, the system must bear more itself, resulting in a larger relative loss. Conversely, as seen in the region where $\mu>0.2$, if excessive margins are collected while the loss covered by the CCP remains unchanged (fixed $\lambda$, larger $\mu$), the relative loss of the system also increases.

For the multi-objective optimization problem \eqref{eq:MOP}, we test two methods for resolution: one is the built-in \texttt{gamultiobj} solver in MATLAB, which is specifically designed for multi-objective problems using genetic algorithm NSGA-II \cite{Deb_NSGA, Deb_evolutionAlg2001} and directly outputs the Pareto front. 
The other is the scalarization method mentioned in \ref{sec: scalar}. The weights vectors in \eqref{eq: weighted problem} are taken uniformly distributed over $\Omega$. 
Given the definitions of $J_1$ and $J_2$, it is easy to get that $z_1^*=0.2$ and $z_2^*=0$. To solve the single-objective problem \eqref{eq: weighted problem} for each weight vector, we employed the  \texttt{particleswarm} \cite{Poli2007_PSO, Coello_PSO} solver in MATLAB. To ensure comparability, both methods are configured to identify $50$ Pareto optimal points. Since the exact global optimal solution remains unknown, we use a grid search approach to establish a reference solution: the parameter space is first finely discretized to calculate the objective function values and the Pareto front is then identified based on the definition of Pareto optimality.

\begin{figure}
	\centering
	   \includegraphics[width=0.65\textwidth]{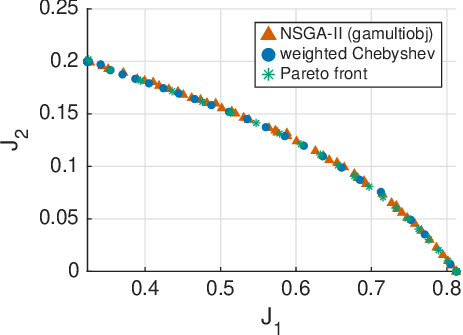}
	\caption{Test 4. Comparison of Pareto fronts obtained by different optimization methods for $s=0.2$ (initial shock intensity). The x-axis represents the relative loss ($J_1$), and the y-axis represents the margin ratio ($J_2$). The results include 50 Pareto optimal solutions generated by the NSGA-II (gamultiobj) algorithm (red triangles) and solutions derived from the weighted Chebyshev scalarization method using 50 different uniformly distributed weight vectors (blue circles). The reference Pareto front (green stars) is identified through a grid search across the parameter space.}
	\label{fig: test4_2}
\end{figure}

The results are shown in Figure \ref{fig: test4_2}. It can be observed that both methods yield uniformly distributed solutions along the Pareto front, which can provide feasible and rational margin strategies for the CCP. Specifically, the system achieves the minimum relative loss $(J_1 \approx 0.3)$ when the margin ratio $J_2 = \mu$ is close to $0.2$. This configuration represents the most resilient state for the CCP under a shock intensity of s=0.2. If a 20\% margin requirement imposes severe liquidity pressure on clearing members during normal conditions, the CCP can select a trade-off point along the Pareto curve (e.g., lowering $\mu$ to $0.1$). Figure \ref{fig: test4_2} explicitly quantifies the precise increase in potential systemic losses ($J_1$ rising from 0.3 to 0.68 approximately) resulting from this margin reduction, allowing the CCP to calibrate margin policies according to current market liquidity and risk tolerance.

\section{Conclusions} \label {sec: Conclusion}
In this study, we bridge the gap between discrete and continuous financial risk modeling by proposing a continuous-time Neutral Delay Differential Equation (NDDE) representation of the DebtRank dynamical model, which provides a more complete view of system trajectories between discrete intervals. The continuous formulation not only ensures mathematical consistency with its discrete counterpart but also facilitates a theoretical analysis of system stability and the existence of analytical solutions. We extend the foundational DebtRank model by incorporating margin requirements into the framework and treating the Central Counterparty’s (CCP) loss-coverage capacity as a time-varying variable, which provides a better understanding of the interplay between margin requirements and network-based contagion. Through solving the multi-objective optimization, the identified Pareto front can be used by CCPs to adapt intervention strategies based on specific risk tolerances.

\section{Acknowledgments}
The research of Jiehong Liu was supported by the EU Marie Curie Doctoral Network DATAHYKING, funded by the European Commission under Grant Agreement No. 101072546. Alessandro Alla and Gabriella Puppo are members of the GNCS group of INDAM. The research of Alessandro Alla and Gabriella Puppo is funded by "Progetto di Ateneo 2025".


\bibliographystyle{unsrt} 
\bibliography{CCPref} 

\end{document}